\documentclass[prl,aps,twocolumn,superscriptaddress,
floatfix,preprintnumbers,nofootinbib,longbibliography]{revtex4-2}

\usepackage{amsmath,amssymb}
\usepackage{graphicx}
\usepackage{xcolor}
\usepackage{booktabs}
\usepackage{orcidlink}
\usepackage{xspace}
\usepackage{hyperref}
\usepackage[capitalise,nameinlink]{cleveref}

\newcounter{emsec}
\renewcommand{\theemsec}{\Alph{emsec}}
\crefname{emsec}{Appendix}{Appendices}
\Crefname{emsec}{Appendix}{Appendices}
\newcommand{\emsection}[1]{%
  \par\medskip\refstepcounter{emsec}\setcounter{equation}{0}%
  \noindent\emph{Appendix \theemsec:~#1}}
  
\newcommand{\be}{\begin{equation}}
\newcommand{\ee}{\end{equation}}
\newcommand{\bsub}{\begin{subequations}}
\newcommand{\esub}{\end{subequations}}

\newcommand{\mevnospace}{\ensuremath{{\mathrm{\,Me\kern -0.1em V}}}}
\newcommand{\gevnospace}{\ensuremath{{\mathrm{\,Ge\kern -0.1em V}}}}

\newcommand{\gev}{\gevnospace\xspace}
\newcommand{\diff}{\ensuremath{{\mathrm{d}}}}

\newcommand{\ie}{{\it i.e.}\xspace}
\newcommand{\eg}{{\it e.g.}\xspace}

\newcommand{\re}{\ensuremath{\mathrm{Re}\,}}
\newcommand{\im}{\ensuremath{\mathrm{Im}\,}}
\newcommand{\amp}{\ensuremath{\mathcal{A}}}

\begin{document}

\title{Reconstruction of scattering amplitudes with generative models}

\newcommand{\agh}{AGH University of Krakow, Faculty of Physics and Applied Computer Science, PL-30-059 Krak\'ow, Poland}
\newcommand{\barcelona}{Departament de F\'isica Qu\`antica i Astrof\'isica and Institut de Ci\`encies del Cosmos, Universitat de Barcelona, E-08028, Barcelona, Spain}
\newcommand{\bu}{Department of Computer Science, College of Computer Science and Information Technology, Al-Baha University, Al-Baha, Alaqiq 65779, Saudi Arabia}
\newcommand{\catania}{INFN Sezione di Catania, I-95123 Catania, Italy}
\newcommand{\genova}{INFN sezione di Genova, I-16146 Genova, Italy}
\newcommand{\unige}{Università di Genova, I-16146 Genova, Italy}
\newcommand{\ceem}{Center for Exploration of Energy and Matter, Indiana  University, Bloomington, Indiana 47403, USA}
\newcommand{\indiana}{Department of Physics, Indiana  University, Bloomington, Indiana 47405, USA}
\newcommand{\jlab}{Thomas Jefferson National Accelerator Facility, Newport  News, Virginia 23606, USA}
\newcommand{\messina}{Dipartimento di Scienze Matematiche e Informatiche, Scienze Fisiche e Scienze della Terra,
Universit\`a degli Studi di Messina, I-98166 Messina, Italy}
\newcommand{\odu}{Department of Computer Science, Old Dominion University, Norfolk, Virginia 23529, USA}
\newcommand{\glasgow}{School of Physics and Astronomy, University of Glasgow, Glasgow, G12 8QQ, UK}

\author{G.~\surname{Monta\~na}\orcidlink{0000-0001-8093-6682}}
\affiliation{\barcelona}
\author{J.~\surname{Xu}\orcidlink{0000-0002-3575-2128}}
\affiliation{\odu}
\author{T.~\surname{Alghamdi}\orcidlink {0000-0002-5640-3824}}
\affiliation{\bu} 
\author{M.~\surname{Battaglieri}\orcidlink{0000-0001-5002-8771}}
\affiliation{\genova}
\author{\L.~\surname{Bibrzycki}\orcidlink{0000-0002-6117-4894}}
\affiliation{\agh}
\author{G.~\surname{Foti}\orcidlink{0009-0000-9791-3823}}
\affiliation{\messina}
\affiliation{\catania}
\author{D.~I.~\surname{Glazier}\orcidlink{0000-0002-8929-6332}}
\affiliation{\glasgow}
\author{Y.~\surname{Li}\orcidlink{0000-0003-0178-1876}}
\affiliation{\odu}
\author{V.~\surname{Mathieu}\orcidlink{0000-0003-4955-3311}}
\affiliation{\barcelona}
\author{A.~\surname{Pilloni}\orcidlink{0000-0003-4257-0928}}
\affiliation{\messina}
\affiliation{\catania}
\author{A.~P.~\surname{Szczepaniak}\orcidlink{0000-0002-4156-5492}}
\affiliation{\jlab}
\affiliation{\indiana}
\affiliation{\ceem}

\date{\today}

\begin{abstract}
Cross sections fix the modulus of the scattering amplitude but not its phase. We reconstruct the full complex amplitude from differential cross sections with a generative adversarial network whose generator proposes amplitudes and whose discriminator sees only the corresponding cross sections, with unitarity and causality imposed as penalties in the loss function.
Without assuming a functional form or truncating the partial-wave expansion, the reconstruction relies only on $S$-matrix principles, with minimal model dependence.
In a $\pi\pi$-like benchmark with overlapping $S$- and $P$-wave resonances representative of the $f_0(500)$ and $\rho(770)$ and $5\%$--$15\%$ noise, the method recovers the phase shifts to within a few degrees. 
\end{abstract}

\maketitle

\emph{Introduction.}---
Most of what is known about the spectrum of hadrons comes from scattering experiments, yet the object that encodes the dynamics, the scattering amplitude, is never measured directly. Resonances, the excited states of QCD, are poles of the amplitude in the complex energy plane. They show up as rapid variations of the phase of the amplitude, not only as peaks in its modulus, so identifying them requires the complex amplitude~\cite{JPAC:2021rxu}. Detectors, however, record cross sections and spin observables, which are bilinear in the amplitudes and therefore insensitive to an overall phase that can vary with energy and angle. Reconstructing the amplitude from cross-section data is thus an ill-posed inverse problem~\cite{Martin:1969xs}. It becomes tractable when the amplitude is required to satisfy the general constraints of $S$-matrix theory: unitarity, analyticity (rooted in causality), and crossing symmetry, which tie the phase of the amplitude to its modulus and fix its analytic structure~\cite{Hanhart:2026sjg}.

In practice, the missing phase is supplied by assuming a functional form for the amplitude.
Isolated, narrow resonances are fitted with simple lineshapes such as Breit--Wigner (BW) functions. Overlapping states, by contrast, interfere, and disentangling them requires partial-wave analyses or the extraction of angular moments~\cite{JPAC:2021rxu}. Truncating the partial-wave series introduces systematic uncertainties, the unmeasured phase leads to discrete reconstruction ambiguities~\cite{Barrelet:1971pw}, and energy-dependent analyses, which tame the ambiguities by imposing smooth energy dependence and analyticity, carry their model dependence into the extracted resonance parameters. These choices supply by hand much of the information on the phase that the $S$-matrix constraints already contain.

In this work we let these principles, rather than a functional form, regularize the inverse problem.
The amplitude is represented by a neural network, a flexible function approximator with no fixed analytic form, and is constrained only by the $S$-matrix properties that it must satisfy, imposed as penalties in the loss as in physics-informed neural networks~\cite{Raissi:2017zsi}. The model dependence then lies in which fundamental properties are enforced, a far less contentious choice than a lineshape or a truncation.
Because the inverse problem has intrinsic ambiguities, we use a generative model, which returns
a distribution of amplitudes compatible with the data instead of a single best fit. 
Specifically, we use a generative adversarial network (GAN)~\cite{Goodfellow:2014upx}. GANs are widely used in particle physics~\cite{Feickert:2021ajf}, \eg for event generation~\cite{Alanazi:ijcai2021}, fast simulation~\cite{Paganini:2017dwg}, unfolding of detector effects~\cite{Bellagente:2019uyp,Alanazi:PRD2022,Alghamdi:2023emm}, and complement other machine-learning approaches to hadron spectroscopy~\cite{Sombillo:2020ccg,Sombillo:2021rxv,Ng:2021ibr,Smith:2026lcj}. 
In our GAN, the generator and discriminator act on different objects: the generator proposes complex amplitudes, which are unobservable, while the discriminator compares only the corresponding cross sections, obtained through a fixed, differentiable physics layer, with the data. Unitarity and causality are imposed as penalty terms in the loss function. 

Neural networks have been used to reconstruct the phase of an amplitude at fixed energy from its exactly known modulus \cite{Dersy:2023job,Niarchos:2024onf}. We go further and reconstruct the full energy and angular dependence from noisy cross sections and resolve the ambiguity left by unitarity with causality.
Since some trainings converge to unphysical amplitudes that describe the data equally well, we select trained networks with a criterion that does not use the true amplitude. 
In a benchmark with a $\pi\pi$-like amplitude, the unitarity and causality constraints suffice to recover modulus and phase without assuming a specific functional form or a maximal partial wave, for experimental noise, modeled by a Gaussian, of up to 15\% in the
cross section.

\vspace{0.5em}
\emph{Amplitude and observable.}---
Elastic $\pi\pi$ scattering below the $K\bar{K}$ threshold provides a natural benchmark for amplitude reconstruction: it involves spinless particles in a $2\to2$ process, 
yet exhibits genuine resonant dynamics.
The amplitude $\amp$ depends on the center-of-mass energy squared $s$ and on $z\equiv\cos\theta$, with $\theta$ the scattering angle. Its partial-wave expansion is 
\begin{align}
  \amp(s,z)&=\sum_{\ell=0}^\infty (2\ell+1)\,a_\ell(s)P_\ell(z) \ , 
\end{align}
with corresponding projections,
\begin{align}
  a_{\ell}(s)&=\frac{1}{2}\int_{-1}^{+1}\!\diff z\,P_{\ell}(z)\,\amp(s,z) \ ,
  \label{eq:pw}
\end{align}
where $P_{\ell}$ are the Legendre polynomials.
We work in the region $s\in[(2m_{\pi})^{2},\,1\gev^{2}]$, where the reaction is elastic to a very good approximation and dominated by $\ell=0$ and $1$. The partial waves are normalized as $a_\ell=e^{i\delta_\ell}\sin\delta_\ell$, with $\delta_\ell$ the phase shift.

For spinless particles the only observable is the differential cross section, 
\be
  \frac{\diff\sigma}{\diff\Omega}
  = \frac{1}{k^2}\,|\amp(s,z)|^{2} \ ,
  \label{eq:dsigma}
\ee
with $k$ the center-of-mass momentum. Since $k$ is known, we work with $k^2\diff\sigma/\diff\Omega=|\amp(s,z)|^2$.
\Cref{eq:dsigma} fixes $|\amp|$ at each point in kinematic space but is
invariant under any local rotation $\amp(s,z)\to e^{i\chi(s,z)}\amp(s,z)$. 
Reconstructing $\amp$ from $\diff\sigma/\diff\Omega$ is therefore an ill-posed inverse problem. The $S$-matrix constraints described below progressively collapse this phase freedom down to the physical solution. 

\begin{figure}[t!]
    \centering
    \includegraphics[width=\columnwidth]{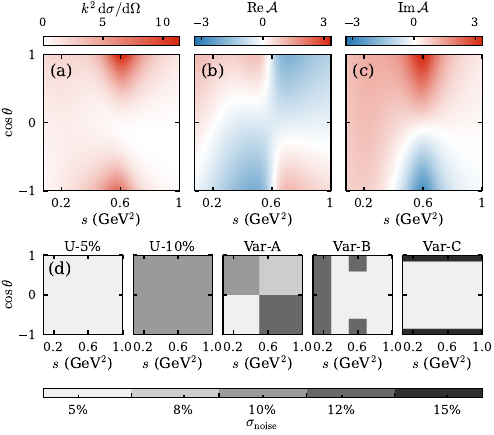}
    \caption{Truth model on the $64\times64$ grid in $(s,z)$, with $z=\cos\theta$. (a) Cross section $k^2\diff\sigma/\diff \Omega$, (b) real and (c) imaginary part of the truth amplitude. (d) Relative noise $\sigma_\text{noise}(s,z)$ for the five scenarios (U: Uniform, Var: Variable).}
    \label{fig:truth_noise}
\end{figure}

\vspace{0.5em}
\emph{Truth model.}---
To generate pseudodata we use the two dominant waves,
\be
  \amp_{\mathrm{truth}}(s,z)=a_{0}(s)+3\,a_{1}(s)\,z \ ,
  \label{eq:truth}
\ee
each a relativistic BW with constant width
\be
  a_{\ell}(s)=\frac{m_{\ell}\,\Gamma_{\ell}}
  {m_{\ell}^{2}-s-i\,m_{\ell}\,\Gamma_{\ell}}\ ,
  \label{eq:bw}
\ee
with masses and widths representative of the $f_{0}(500)$ and $\rho(770)$ (\cref{app:model}).\footnote{In $\pi\pi$ scattering, the two resonances belong to different isospin amplitudes. Combining them in a single elastic channel provides a minimal test case and does not affect the method.} The cross section [\cref{fig:truth_noise}(a)] is dominated by the $\rho$ peak, with a forward-backward asymmetry from $S$--$P$ interference. The truncation in \cref{eq:truth} only defines the data: the reconstruction assumes neither a BW shape nor a maximal partial wave. 

\vspace{0.5em}
\emph{Unitarity.}---
In the elastic region, unitarity of the $S$ matrix requires~\cite{Collins} 
\be
  \im\amp(s,z)
  = \frac{1}{4\pi}\int_{0}^{2\pi}\diff\phi\int_{-1}^{+1}\diff z'\,
    \amp(s,z')\,\amp^{*}(s,z'') \ ,
  \label{eq:unitarity_full}
\ee
where $z''=zz'+\sqrt{1-z^{2}}\sqrt{1-z'^{2}}\cos\phi$. Projected onto partial waves, it states that each partial wave lies on the unitarity circle,
\be
  \im a_{\ell}(s) = |a_{\ell}(s)|^{2} \ ,
  \label{eq:unitarity_pw}
\ee
which the BW form \cref{eq:bw} satisfies exactly.

\Cref{eq:unitarity_full} relates the phase of $\amp$ to its modulus, which is fixed by \cref{eq:dsigma}, and so unitarity reduces the continuous phase freedom to a discrete set of ambiguities, discussed below. 
We impose it on the full amplitude, rather than generating a finite set of partial waves, so that no truncation is assumed, and obtain the $a_{\ell}(s)$ \emph{a posteriori} from \cref{eq:pw}.

\vspace{0.5em}
\emph{Causality.}---
Unitarity leaves at least one discrete ambiguity: the transformation $\amp\to-\amp^{*}$, \ie $\delta_{\ell}\to\pi-\delta_{\ell}$, leaves both \cref{eq:dsigma} and \cref{eq:unitarity_full} invariant. Additional, nontrivial solutions can exist when the amplitude is large~\cite{Martin:1969xs,Crichton:1966}.
Causality distinguishes the two solutions, as it imposes a lower bound on the energy derivative of the phase shift, known as the Wigner bound~\cite{Wigner:1955zz}.  
We impose the stronger condition of a monotonically rising phase shift 
\be
  \frac{\diff\delta_{\ell}}{\diff s}\geq 0 \ ,
  \label{eq:derivative}
\ee
for $\ell=0,1$ at all energies of the grid, appropriate in the absence of bound states or repulsive interaction. 
This selects the physical branch over its time-advanced mirror.%
\footnote{With large backgrounds or overlapping resonances in the same wave, \cref{eq:derivative} should be relaxed to the Wigner bound itself, which allows a limited decrease.} Higher waves are constrained by unitarity only. Since $\amp\to-\amp^*$ acts on all partial waves (flipping a single wave would change the cross section), fixing the branch in the dominant waves fixes it for the full amplitude. This requires only that some wave has a rising phase. We checked this with two tests: with the penalty on $\ell=0$ only, trainings still reach the physical solution, although less often, and a $D$ wave with the tail of the $f_2(1270)$ resonance added to the truth is reconstructed without imposing any causality penalty on $\ell=2$.

\begin{figure}[t!]
    \centering
    \includegraphics[width=\linewidth]{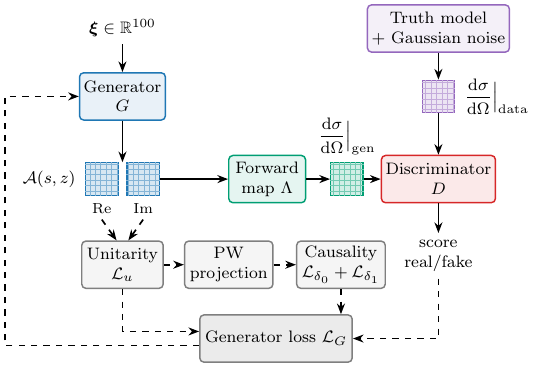}
    \caption{$S$-matrix informed GAN for amplitude reconstruction. The generator $G$ maps latent vector $\boldsymbol{\xi}$ to a complex amplitude $\amp(s,z)$, which the physics layer $\Lambda$ maps to a cross section $k^2\diff\sigma/\diff\Omega|_{\rm gen}$. The discriminator $D$ compares it with noisy replicas $k^2\diff\sigma/\diff\Omega|_{\rm data}$. Unitarity and causality enter as penalties in the generator loss.}\label{fig:pipeline}
\end{figure}

\vspace{0.5em}
\emph{Generative approach.}---
Cross section and amplitude are represented as images on a common $N_{s}\times N_{z}$ grid $\{s_i,z_j\}$. The GAN used consists of three modules: a generator $G$, a differentiable physics layer $\Lambda$, and a discriminator $D$ (\cref{fig:pipeline}).
The generator is a convolutional neural network that maps a latent vector $\boldsymbol{\xi}\in\mathbb{R}^{100}$ to a two-channel image $(\re\amp,\im\amp)$.
Different $\boldsymbol{\xi}$ yield different amplitudes, so that $G$ defines a distribution of solutions.
The physics layer applies \cref{eq:dsigma},
\be\label{eq:lambda}
  \Lambda\!\left(G(\boldsymbol{\xi})\right)_{ij}
  = (\re\amp_{ij})^{2}+(\im\amp_{ij})^{2},
\ee
followed by a fixed rescaling to the unit interval, applied identically to the data. The discriminator is a convolutional classifier trained to distinguish generated cross sections $\Lambda(G(\boldsymbol{\xi}))\equiv k^2\diff\sigma/\diff\Omega|_{\rm gen}$ from replicas $k^2\diff\sigma/\diff\Omega|_{\rm data}$ of the measured cross section. It sees only cross sections, so it learns to reject cross sections incompatible with the data distribution without any direct supervision of $\amp$. Network architectures are detailed in \cref{app:arch}.

We also tested (weighted) MSE losses without a discriminator, keeping the same physics constraints, which did not allow us to recover the underlying amplitude. 
A pointwise loss condenses the discrepancy between generated and measured cross sections into a single sum over pixels, to which very different patterns can contribute equally.
The discriminator, retrained at each step, instead learns where in $(s,z)$ the generated cross sections differ from the data and steers the generator to those regions.

Since the cross section fixes only $|\amp|$, the adversarial objective alone leaves the phase undetermined. The $S$-matrix constraints enter as differentiable penalties that select the physical solution. The full generator loss is 
\be
  \mathcal{L}_{G}
  = \mathcal{L}_{\rm adv}
  + w_{\rm u}\,\mathcal{L}_{\rm u}
  + \sum_{\ell=0,1} w_{\delta_{\ell}}\,\mathcal{L}_{\delta_{\ell}},
  \label{eq:total_loss}
\ee
where $\mathcal{L}_{\rm u}$ penalizes deviations from \cref{eq:unitarity_full} at every grid point, and $\mathcal{L}_{\delta_\ell}$ penalizes violations of \cref{eq:derivative} by the phases of the projected partial waves $a_\ell(s_i)$, obtained by numerically projecting the generated amplitude with \cref{eq:pw} (\cref{app:arch}).

Some trainings converge to unphysical amplitudes that still describe the cross section. We keep only networks whose largest violation of the physics penalties,
\bsub
\begin{align}\label{eq:umax}
    U_{\max}&=\max_s\sum_{\ell\leq5}\langle\big|\im a_\ell(s)-|a_\ell(s)|^2\big|\rangle \ , \\
    C_{\max}&=\max_s\sum_{\ell=0,1}\big\langle\max\big(0,-\Delta\delta_\ell(s)\big)\big\rangle \ , \label{eq:cmax}
\end{align}
\esub
lie below the thresholds $U_{\textrm{thr}}$ and $C_{\textrm{thr}}$, where $\langle \cdot\rangle$ is the average over generated samples and $\Delta\delta_\ell$ is the increment of the phase shift between neighboring energies. Neither criterion requires any knowledge of the truth (\cref{app:train}). 

\vspace{0.5em}
\emph{Validation setup.}---
The truth cross section on the grid is multiplied by Gaussian noise, $1+\sigma_{\rm noise}(s,z)\eta_0$, to produce a single ``measurement'', $k^2\diff\sigma/\diff \Omega|_{\rm obs}$, as in an actual experiment.
The training set consists of replicas of this measurement, each distorted again with noise of the same size (\cref{app:model}).
Without replicas, the discriminator would reject all but the single measured image, and training would not converge.

We consider uniform noise of $5\%$ and $10\%$ (Uniform-$5\%$, Uniform-$10\%$), and three scenarios (Variable-A, B, C) in which the noise varies between $5\%$ and $15\%$ across $(s,z)$, mimicking the phase-space dependent uncertainties of a real detector [\cref{fig:truth_noise}(d)]. 

\vspace{0.5em}
\emph{Results.}---
In a calibration with 20 networks per scenario, the final values of $U_{\max}$ and $C_{\max}$ together separate the networks that reproduce the truth amplitude from those that do not. We set the thresholds accordingly and train until each scenario has $N_{\rm GAN}=20$ accepted networks (\cref{app:train}). Central values and $68\%$ and $90\%$ bands are percentiles over samples of the 20 GANs, so they include the spread within and across trainings.

The ensemble-mean cross section reproduces the energy and angular structure of the measurement in every scenario. Its pull with respect to the data is
\be
  \mathcal{P}_{\rm obs}(s,z)=\frac{\langle k^2\diff\sigma/\diff\Omega\rangle_{\rm gen}-\,k^2\diff\sigma/\diff\Omega|_{\rm obs}}{\Delta_{\rm obs}} \ ,
  \label{eq:pull2}
\ee
with $\Delta_{\rm obs}$ the experimental uncertainty. The resulting $\chi^2/N\equiv \sum \mathcal{P}_{\rm obs}^2/N$ over the $N=64\times 64$ points is $0.30$--$0.81$, while single GANs have a median $\chi^2/N$ of $0.85$--$2.0$ (\cref{app:results}, \cref{tab:results}, \cref{fig:pulls}). Each GAN partly follows the fluctuations of the measurement on which all are trained and deviates from it in its own way. Averaging removes the individual deviations but keeps the shared fluctuations, which small higher waves can absorb.
In the two-dimensional images (\cref{app:results}, \cref{fig:images2d}), the residual structure in the cross-section pull lies along the zero of the cross section, and near the upper end of $s$. The pulls of $\re\amp$ and $\im\amp$ with respect to the truth
give $\chi^2/N=0.4$--$1.4$, comparable to the range obtained when a generated sample replaces the truth. The bands are therefore consistent with the actual deviations (\cref{app:results}). Coherent deviations remain at the $\rho$ peak and along the line where $\re\amp$ changes sign, with the same shape in all scenarios. They correspond to the deviations of the phase shifts near the $\rho$ discussed below.

\begin{figure}[b!]
    \centering
    \includegraphics[width=0.9\linewidth]{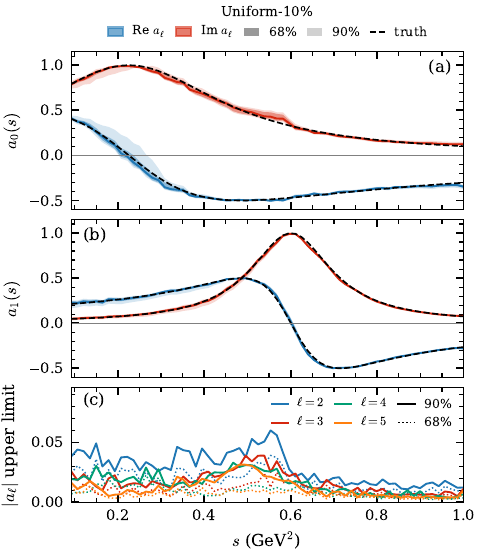}
    \caption{Reconstructed partial waves for Uniform-$10\%$. (a) $S$ and (b) $P$ wave: real and imaginary parts, ensemble median with $68\%$ and $90\%$ bands, and truth (dashed). (c) Upper limits on $|a_\ell|$ at $90\%$ (solid) and $68\%$ (dotted) for $\ell=2,...,5$, which vanish in the truth model.}
    \label{fig:pw}
\end{figure}

\Cref{fig:pw} shows the partial waves projected with \cref{eq:pw} for Uniform-$10\%$. The other scenarios are similar.
The real and imaginary parts of the $S$ and $P$ waves agree with the truth within the bands and satisfy \cref{eq:unitarity_pw}. Although no truncation is imposed, the higher partial waves are consistent with zero: the $90\%$ upper limit on $|a_{2,...,5}|$ stays below $0.07$ in all scenarios. The method thus finds the two-wave content of the data without being told how many waves to fit.

\begin{figure}[htbp!]
    \centering
    \includegraphics[width=0.9\linewidth]{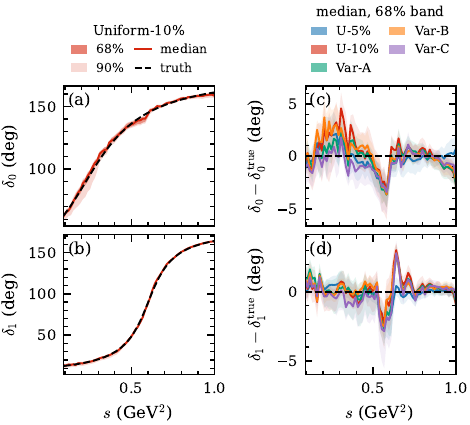}
    \caption{Phase shifts. (a) $\delta_0$ and (b) $\delta_1$ for Uniform-$10\%$: ensemble median with $68\%$ and $90\%$ bands, and truth (dashed). (c), (d) Deviation from the truth in the five scenarios: median and $68\%$ band.}
    \label{fig:ps}
\end{figure}

The phase shifts (\cref{fig:ps}) follow the truth from threshold through the $f_0(500)$ and $\rho(770)$ resonances to $s=1\gev^2$. Away from the $\rho$, the median deviates by at most $2$--$5^\circ$ for $\delta_0$ and $1$--$1.5^\circ$ for $\delta_1$, depending on the scenario. Between $s\approx 0.55$ and $0.65\gev^2$, where $\delta_1$ rises fastest, the deviation reaches $2$--$3^\circ$ and has a similar shape across all scenarios, so it is a systematic effect of the method rather than a statistical one. The $68\%$ bands have a typical half-width of $1$-$1.5^\circ$ for $\delta_0$ and $0.5$--$1^\circ$ for $\delta_1$ and cover the truth in $62$--$78\%$ and $66$--$81\%$ of the energy bins, respectively (\cref{app:results}, \cref{tab:results}), for the pseudo-measurement used. They are dominated by the spread between networks rather than by the spread of the samples of a single network. A few of the selected GANs deviate from the others at $s\lesssim 0.3\gev^2$, where $k^2\diff\sigma/\diff\Omega$ is small, widening the $90\%$ bands without shifting the median, as seen in \cref{fig:pw}(a) and \cref{fig:ps}(a) at low $s$.

Since all networks are trained on the same measurement, the bands represent the spread of solutions compatible with these data and $S$-matrix constraints, not the propagated experimental uncertainty: the $68\%$ half-width for $\delta_0$ grows only from $1.3^\circ$ to $1.5^\circ$ between Uniform-$5\%$ and Uniform-$10\%$. Training each network on its own fluctuated copy of the measurement widens the bands without improving the coverage (\cref{app:train}). Propagating the experimental uncertainty, \eg by resampling the measurement, would require a full ensemble of GANs for each pseudo-measurement, which is computationally expensive with the present approach. Since our aim here is to establish that the amplitude can be reconstructed from $S$-matrix principles alone using generative models, we defer it until more efficient training strategies are available.

\vspace{0.5em}
\emph{Conclusion.}---
We have shown that the full complex scattering amplitude can be reconstructed from differential cross sections with a generative model constrained only by general $S$-matrix principles. In a benchmark with overlapping $S$- and $P$-wave resonances and noise of up to $15\%$, unitarity and causality steer a GAN to the physical solution, and criteria based on these physics constraints identify the trainings that reach it. The selected networks reproduce the $S$ and $P$ waves, with phase shifts within a few degrees of the truth, and the higher waves are consistent with zero without a truncation being imposed.

The approach moves the assumptions of amplitude analysis from the choice of a model to the choice of physical principles, which can be stated, tested, and relaxed one at a time. Discrete ambiguities, traditionally resolved by continuity in energy, are resolved here by causality. Since the method uses only measured observables and general principles, it applies to other reactions, notably the exclusive processes studied at Jefferson Lab, where polarization observables can supply the additional constraints required by spin. Inelastic unitarity or analyticity in the scattering angle, as well as kinematic constraints on helicity amplitudes, can enter as further penalties, at the price of a more challenging adversarial training. Overcoming the technical challenge of combining many constraints robustly would turn the framework presented here into a practical tool for extracting amplitudes, and ultimately resonances, directly from data.

\emph{Data availability.}---
The code that generates the pseudodata and trains and selects the networks will be made publicly available.

\emph{Acknowledgements.}---
We thank Nobuo Sato for useful discussions during the early stages of this work.
GM is a Beatriu de Pin\'os Fellow, supported by grant BP 2024 00189, funded by AGAUR. VM is a Serra H\'nter Professor. GM and VM acknowledge financial support from grant \mbox{CEX2024-001451-M} (Unidad de Excelencia ``Mar\'ia de Maeztu'') and project \mbox{PID2023-147112NB-C21}, funded by \mbox{MICIU/AEI/10.13039/501100011033} and by ERDF, EU, as well as from the European Union's Horizon Europe research and innovation programme under Grant Agreement No.~101292522 (HADRON-2030). 
TA acknowledges the support of Al-Baha University, Saudi Arabia. The work of \L{}B was partially supported by the “Excellence Initiative – Research University” programme at AGH University of Krakow. DG is supported by the UK Science and Technology Facilities Council under grant ST/V00106X/1.
This work was supported by the U.S.~Department of Energy contract \mbox{DE-AC05-06OR23177}, under which Jefferson Science Associates, LLC operates Jefferson Lab, by U.S.~Department of Energy Grant Nos.~\mbox{DE-FG02-87ER40365}, and \mbox{DE-SC0011090}, and it contributes to the aims of the U.S.~Department of Energy \mbox{ExoHad} Topical Collaboration, contract \mbox{DE-SC0023598}. The work of YL is partially supported by the U.S. Department of Energy, Office of Science, Office of Nuclear Physics, Office of Advanced Scientific Computing Research through the Scientific Discovery through Advanced Computing (SciDAC) program, under contracts DE-AC02-06CH11357, DE-AC05-06OR23177, and DE-SC0023472, for the award {\it Femtoscale Imaging of Nuclei using Exascale Platforms}, the EXCLAIM collaboration under the DOE grants DE-SC0016286 and DE-SC0024644, and by the Center for Nuclear Femtography (CNF), administrated by the Southeastern Universities Research Association under an appropriation from the Commonwealth of Virginia under contract No. C2024-FEMT-011-02.

\bibliographystyle{apsrev4-2}
\bibliography{bibliography}
\clearpage
\newpage
\section*{End Matter}
\renewcommand{\theequation}{\theemsec\arabic{equation}}
\renewcommand{\theHequation}{\theemsec\arabic{equation}}   

\emsection{Truth model and pseudodata.}--- \label{app:model}
Cross sections and amplitudes are discretized on an $N_{s}\times N_{z}=64\times64$ grid, uniform in $s\in\big[(2m_{\pi})^{2},1\gev^{2}\big]$ and $z\in[-1,1]$.
The truth model [\cref{eq:truth,eq:bw}] uses resonance parameters $m_{0}=0.475\gev$, $\Gamma_{0}=0.55\gev$ for the $S$ wave and $m_{1}=0.775\gev$, $\Gamma_{1}=0.147\gev$ for the $P$ wave, with $m_\pi=0.13957\gev$~\cite{ParticleDataGroup:2026aaa}. It is not meant to reproduce measured $\pi\pi$ data. With a constant width, for instance, the $S$ wave does not vanish at threshold. Rather, any amplitude obeying elastic unitarity provides a valid closure test.
The truth cross section and the output of the physics layer $\Lambda$, \cref{eq:lambda}, are rescaled to $[0,1]$ by a fixed affine map, set by the extrema of the truth cross section (for real data, of the measurement). 

Noise is multiplicative and is applied in two stages, with the noise map $\sigma_{\rm noise}(s,z)$. A single realization, 
\be
k^2 \diff\sigma/\diff\Omega|_{\rm obs}=k^2 \diff\sigma/\diff\Omega|_{\rm truth}[1+\sigma_{\rm noise}(s,z)\,\eta_0] \ ,
\ee
plays the role of the measurement, and $10\,240$ replicas, 
\be \label{eq:replicas}
k^2 \diff\sigma/\diff\Omega|_{\rm data}=k^2\diff\sigma/\diff\Omega|_{\rm obs}\,[1+\sigma_{\rm noise}(s,z)\,\eta] \ ,
\ee
with a new $\eta$ for each, form the training data set. Here $\eta_0,\eta\sim\mathcal{N}(0,1)$ are independent for each pixel, and the same draws are used in all scenarios, which differ only in the noise map [\cref{fig:truth_noise}(d)]: $\sigma_{\rm noise}=0.05$ and $0.10$ for Uniform-$5\%$ and Uniform-$10\%$, values between $0.05$ and $0.12$ in the four quadrants of the $(s,z)$ plane for Variable-A, and a $0.05$ background with regions of $0.12$ at low $s$ and near the $\rho$ (Variable-B) or of $0.15$ at forward and backward angles (Variable-C). For the pull, \cref{eq:pull2}, $\Delta_{\rm obs}=\sigma_{\rm noise}k^2 \diff\sigma/\diff\Omega|_{\rm obs}$, with the cross section replaced by $1\%$ of its maximum where it is smaller, to avoid vanishing uncertainties. 

\emsection{Network architectures and loss functions.}--- \label{app:arch}
The generator maps the latent vector $\boldsymbol{\xi}\in\mathbb{R}^{100}$ through a fully connected layer to a $4\times64\times64$ tensor, four transposed convolutions (channel progression $4\!\to\!64\!\to\!64\!\to\!64\!\to\!64$, kernel size $17$, stride $1$, padding $8$) and a $3\times3$ convolution onto two output channels $(\mathrm{Re}\,\amp,\mathrm{Im}\,\amp)$. The large kernels let each pixel see a broad region of the $(s,z)$ plane, capturing the smooth, long-range structure of the amplitude. Hidden layers use batch normalization and LeakyReLU ($\alpha=0.2$) activations.
The discriminator operates on single-channel cross-section images. It has two strided convolutional blocks (channel progression $1\!\to\!64\!\to\!128$, kernel size $4$, stride $2$, padding $1$) and two fully connected layers (sizes $128\cdot16^2\!\to\!64\!\to\!1$), with LeakyReLU ($\alpha=0.2$), dropout for regularization and spectral normalization to stabilize training~\cite{Miyato:2018tgo}. Weights are initialized with the He scheme~\cite{He:2015dtg}.

We use a least-squares GAN~\cite{mao2017least}. 
The discriminator regresses its score onto the target label $b=0.9$ for replicas and $0$ for generated cross sections,
\be
  \mathcal{L}_{D}
  = \tfrac{1}{2}\,\big\langle\big(D\big(k^2\tfrac{\diff\sigma}{\diff\Omega}\big|_{\rm data}\big)-b\big)^{2}\big\rangle
  + \tfrac{1}{2}\big\langle D\big(\Lambda(G(\boldsymbol{\xi}))\big)^{2}\big\rangle \ ,
  \label{eq:disc_loss}
\ee
where $\langle\cdot\rangle$ denotes the mean over the batch and the smoothened label $b<1$ limits discriminator overconfidence~\cite{szegedy2016rethinking}. The generator is driven by 
\be
\mathcal{L}_{\rm adv}=\big\langle\big(D\big(\Lambda(G(\boldsymbol{\xi}))\big)-b\big)^{2}\,\big\rangle \ .
\ee

For \emph{unitarity}, the integral $\mathcal{I}_{ij}$ of~\cref{eq:unitarity_full} is evaluated with Simpson's rule in $z'$ (with an end correction to account for the even number of grid points) and the trapezoidal rule in $\phi$ ($N_{\phi}=10$), with $\amp(s,z'')$ interpolated linearly on the $z$ grid. With the residuals $r^{\rm R}_{ij}=\mathrm{Im}\,\amp_{ij}-\mathrm{Re}\,\mathcal{I}_{ij}$ and $r^{\rm I}_{ij}=\mathrm{Im}\,\mathcal{I}_{ij}$, the penalty combines an $L_{1}$ and an $L_{2}$ term,
\be
  \mathcal{L}_{\rm u}
  = \frac{1}{N_sN_z}\sum_{ij}\big\langle\,
      |r^{\rm R}_{ij}|+|r^{\rm I}_{ij}|
      +(r^{\rm R}_{ij})^{2}+(r^{\rm I}_{ij})^{2}
    \,\big\rangle \ .
  \label{eq:unitarity_loss}
\ee
For \emph{causality}, the $a_{\ell}(s)$ are projected with \cref{eq:pw} using Simpson's rule. Since the phase shift is ill-defined near zeros of $a_\ell$, 
we use only its finite-difference increment,
\be
  \Delta\delta_{\ell,i}
  = \frac{\mathrm{Re}\,a_{\ell,i}\,\Delta\mathrm{Im}\,a_{\ell,i}
         -\mathrm{Im}\,a_{\ell,i}\,\Delta\mathrm{Re}\,a_{\ell,i}}
         {|a_{\ell,i}|^{2}+\varepsilon} \ ,
  \label{eq:dphase}
\ee
with $\Delta x_i=x_{i+1}-x_i$ and a regulator $\varepsilon=10^{-3}$, small compared with $|a_\ell|^2$ for $\ell=0,1$ over the whole grid. With the violation $v_{\ell,i}=\max(0,-\Delta\delta_{\ell,i})$, the penalty for each wave is 
\be
  \mathcal{L}_{\delta_{\ell}}
  = \sum_{i=1}^{N_{s}-1}
    \big\langle v_{\ell,i}\big\rangle+\frac{1}{N_{s}-1}\sum_{i=1}^{N_{s}-1}\big\langle v_{\ell,i}^{2}\big\rangle \ ,
  \label{eq:phase_loss}
\ee
where the $L_1$ term is summed, not averaged, so that violations confined to a few bins are not diluted.

To mitigate conflicts between the physics gradients of $\mathcal{L}_{\rm u}$ and $\mathcal{L}_{\delta_{0}}+\mathcal{L}_{\delta_{1}}$, we use gradient surgery (PCGrad)~\cite{yu2020gradient}, which projects out mutually opposing components. The gradient of the adversarial term $\mathcal{L}_{\rm adv}$ is added unmodified, so that every generator update keeps the direction that improves agreement with the data. Thus, \cref{eq:total_loss}, with weights set to 1, is schematic for the actual update.


\emsection{Training, selection and uncertainties.}--- \label{app:train}
Both networks are optimized with Adam using batches of 256 and learning rates of $10^{-4}$ for the generator and $10^{-5}$ for the discriminator. The slower discriminator stabilizes the adversarial game. The generator learning rate is reduced by a factor of 5 once $\mathcal{L}_{\rm u}<0.04$, to help convergence in the last stage of training, which in all accepted networks happens shortly before acceptance. A training stops as soon as it passes the convergence test on the statistics $U_{\max}$ and $C_{\max}$ described below, and a training that has not passed it after 100 epochs is discarded.

$U_{\max}$ [\cref{eq:umax}] and $C_{\max}$ [\cref{eq:cmax}] are computed every two epochs from 500 generated samples, with $a_\ell$ projected up to $\ell=5$ and smoothed over three energy bins. 
In the calibration (20 networks per scenario, trained for 100 epochs), the final values form a group with $U_{\max}\le0.048$ and $C_{\max}\le 0.76$, separated from all other networks, which have $U_{\max}\ge0.057$ or $C_{\max}\gtrsim8$. We set $U_{\rm thr}=0.05$ and $C_{\rm thr}=1$ between these values. Comparison with the truth then confirms that this group is the physical solution, while most of the other networks lie on the mirror solution, over the whole energy range or in parts of it. In the training runs used for the final results, a GAN is accepted once $U_{\max} <U_{\textrm{thr}}$ and $C_{\max} <C_{\textrm{thr}}$ for three consecutive checks after epoch 40, and abandoned at epoch 50 if $U_{\max} >0.15$, a value that no accepted network exceeded at epoch 50 in the calibration, thereby saving computing time.
Obtaining 20 accepted GANs per scenario took 271 trainings (268 GPU hours on NVIDIA A800 GPUs, \cref{tab:results}). Each accepted GAN generates 50 amplitude samples for the results.

\begin{table}[b!]
\begin{tabular}{lccccccc}
\hline
 & & \multicolumn{2}{c}{$\chi^2/N$} & \multicolumn{2}{c}{$68\%$ band} & \multicolumn{2}{c}{$90\%$ band}\\
Scenario & trainings & GAN & mean & $\delta_0$ & $\delta_1$ & $\delta_0$ & $\delta_1$\\
\hline
Uniform-5\%  & 46 & 2.01 & 0.39 & 0.78 & 0.81 & 0.94 & 0.95\\
Uniform-10\% & 48 & 0.85 & 0.30 & 0.72 & 0.77 & 0.91 & 0.89\\
Variable-A   & 66 & 0.98 & 0.37 & 0.73 & 0.70 & 0.92 & 0.91\\
Variable-B   & 57 & 1.92 & 0.81 & 0.62 & 0.72 & 0.91 & 0.89\\
Variable-C   & 54 & 1.55 & 0.64 & 0.73 & 0.66 & 0.92 & 0.92\\
\hline
\end{tabular}
\caption{Number of trainings needed for 20 accepted GANs; $\chi^2/N$ of the cross section with respect to data for single GANs (median over the 20) and for the ensemble mean; fraction of energy bins in which $68\%$ and $90\%$ bands cover the truth.}
\label{tab:results}
\end{table}

We performed two further calibrations on Uniform-$10\%$, with 20 networks each, to test the causality penalty. With the penalty on $\ell=0$ only, 2 of the 20 networks reach the physical solution, against 5 with $\ell=0,1$. With an $f_2(1270)$ $D$ wave added to the truth but the penalty still on $\ell=0,1$, the networks with $U_{\max}<U_{\rm thr}$ and $C_{\max}<C_{\rm thr}$ reproduce $\delta_2$ within $6^\circ$ and $\delta_0$ and $\delta_1$ with deviations comparable to the $S$+$P$ case. In both cases, the thresholds set above accept only the networks that lie on the physical solution, without retuning for the new truth model or constrained waves.

We also tested the replica method of neural-network fits~\cite{Forte:2002fg,NNPDF:2014otw}, training each network on its own fluctuated copy of the measurement, $k^2d\sigma/d\Omega|_{\rm obs}[1+\sigma_{\rm noise}\eta_k]$, with training samples drawn around it as in \cref{eq:replicas}. The samples then scatter by $\sqrt{2}\sigma_{\rm noise}$ around the measurement, which widens the $68\%$ bands of the phase shifts by a factor of $1.3$--$2$ without improving their coverage of the truth and makes the physical solution harder to separate from the wrong ones. We therefore train all networks on the same measurement.

\begin{figure}[t!]
    \centering
    \includegraphics[width=0.9\linewidth]{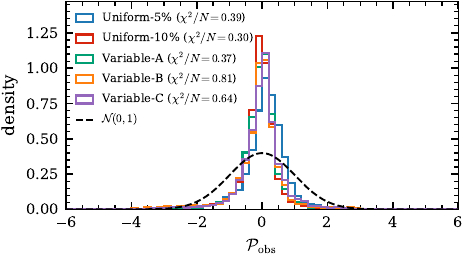} 
    \caption{Pull distributions of the ensemble-mean cross section with respect to the measured data, \cref{eq:pull2}, for the five scenarios, compared to a unit Gaussian (dashed).}
    \label{fig:pulls}
\end{figure}

\begin{figure}[b!]
    \centering
    \includegraphics[width=\linewidth]{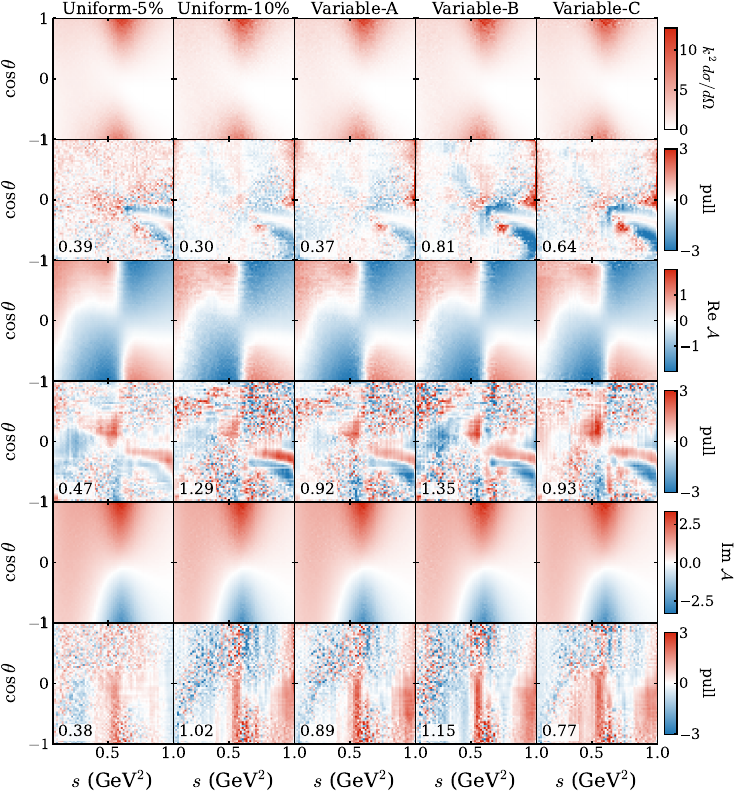}
    \caption{Two-dimensional reconstruction for the five noise scenarios (columns). Rows: ensemble-mean cross section; its pull with respect to data, \cref{eq:pull2}; ensemble-mean $\re\amp$ and its pull with respect to the truth; the same for $\im\amp$. The number in each pull panel is $\chi^2/N$.}
    \label{fig:images2d}
\end{figure}

\emsection{Comparison with the data and the truth.}--- \label{app:results}
\Cref{tab:results} gives $\chi^2/N$ and the coverage of the phase shifts for all scenarios. \Cref{fig:pulls} shows the pull distributions and \cref{fig:images2d} the reconstructed cross section and amplitude in the $(s,z)$ plane with their pulls. The amplitude pulls use the ensemble spread $\sigma_{\rm gen}$, so their $\chi^2/N$ tests the size of the bands. With a generated sample instead of the truth, it lies between about $0.6$ and $1.3$, not exactly 1, because the ensemble mean differs from each sample by patterns coherent over the $(s,z)$ plane. The values with the truth lie in a similar range.

\end{document}